\documentclass[twocolumn,aps,pra,10pt,superscriptaddress,floatfix,showkeys]{revtex4-1}
\usepackage{graphicx,subfigure}
\usepackage{amsmath,amssymb,bm}
\usepackage{float}
\usepackage{color}
\usepackage[normalem]{ulem}
\usepackage{makecell}

\makeatletter
\AtBeginDocument{\let\LS@rot\@undefined}
\makeatother

\begin{document}

\title{Randomized Benchmarking of Microwave Control in an Ensemble Nitrogen-Vacancy Magnetometer}


\author{
Ankita~Chakravarty$^{1,2,*}$,
Arnaud~Carignan-Dugas$^{3}$,
Eva~Dupont-Ferrier$^{1,2}$,
and Yves~Bérubé-Lauzière$^{1,4}$
\\
\medskip
\normalsize{$^{1}$Institut quantique, Université de Sherbrooke, Sherbrooke, Québec, J1K 2R1, Canada}\\
\normalsize{$^{2}$Département de physique, Université de Sherbrooke, Sherbrooke, Québec, J1K 2R1, Canada}\\
\normalsize{$^{3}$Keysight Technologies Canada, Kanata, ON, K2K 2W5, Canada}\\
\normalsize{$^{4}$Département de génie électrique et de génie informatique, Université de Sherbrooke, Sherbrooke, Québec, J1K 2R1, Canada}\\
\medskip
\small{$^{*}$Corresponding author: Ankita Chakravarty (email: Ankita.Chakravarty@USherbrooke.ca)}\\
}

\begin{abstract}
Composite microwave pulses are widely used to make quantum control more robust to pulse imperfections. In ensemble nitrogen-vacancy (NV) 
magnetometers, however, their longer duration can also increase decoherence and exposure to ensemble-specific control errors. In our earlier 
work, we introduced a composite pulse and ZXZXZ Clifford-gate synthesis framework and found similar decay factors for standard and composite 
pulses using standard randomized benchmarking (RB). Here, we extend that study by applying streamlined and extended RB (SRB and XRB) to compare 
gate-set performance across sequence durations shorter than, comparable to, and longer than the sensor coherence time $T_2$. 
Both pulse implementations generate the same single-qubit Clifford gates through a ZXZXZ decomposition based on a calibrated $X_{\pi/2}$ 
pulse. The composite pulses produce larger measured signal contrasts, indicating better preservation of the prepared state during readout, but they do not consistently show 
lower control error or less purity loss. In the short and intermediate regimes, the fitted results show slower SRB decay and 
higher unitarity for the standard pulses. We have not determined whether these differences are statistically significant. 
The two implementations have more similar fitted values in the long regime. Simulations including state-preparation and measurement errors, MW 
miscalibration, and stochastic noise show that the longer composite-pulse duration can offset its improved robustness to 
selected control errors. These results show that composite pulses are not universally better for ensemble NV sensors: their advantage 
depends on the sequence duration relative to the sensor's coherence time.
\end{abstract}



\maketitle

\section{Introduction}\label{sec:introduction}

Ensemble nitrogen-vacancy (NV) magnetometers enable room-temperature vector magnetometry, with 
sensitivity determined by the ensemble size, coherence time, quality of the 
microwave (MW) control used for spin-state manipulation, as well as optical 
initialization and readout \cite{Taylor2008,Barry2020}. Increasing the 
ensemble size improves the fluorescence signal but introduces detuning distributions, MW amplitude 
inhomogeneity, and ensemble-specific decoherence. As a result, control protocols that perform well for an isolated qubit do not necessarily perform well in an ensemble sensor \cite{Doherty2013,Rondin2014}.

In ensemble NV systems, the measured fluorescence contrast is typically not optimized because of incomplete 
optical initialization, imperfect readout, and leakage amongst other imperfections. These state-preparation and 
measurement (SPAM) errors introduce systematic bias and contrast loss that can mask weak magnetic-field 
signals \cite{Khan2024}. Because the amplitudes in such systems are small and SPAM errors are large, 
full quantum-state tomography is impractical: it requires high-fidelity preparation and readout to 
resolve the density matrix reliably. Randomized benchmarking (RB), in contrast, is designed to be 
robust to many SPAM errors and is therefore better suited to characterizing gate performance in this 
regime \cite{Emerson2005,Magesan2011}.

Composite MW pulses constitute one approach to improving control robustness. By distributing a target 
rotation over multiple pulse segments, they can suppress selected coherent errors such as 
pulse-amplitude and detuning errors. In previous work \cite{Chakravarty2026_2}, we introduced a composite pulse to counter 
nitrogen hyperfine structure and a ZXZXZ framework for constructing single-qubit Clifford gates in 
an ensemble NV magnetometer from a single calibrated \(X_{\pi/2}\) primitive and virtual \(R_z\) 
rotations. That work showed that composite pulses reduce error accumulation 
for sequences shorter than the inhomogeneous dephasing time \(T_2^*\), but standard RB did not clearly reveal this advantage when longer 
Clifford sequences were used. This raises the question of whether composite pulses are always better 
than standard pulses in ensemble NV sensors, or whether their longer duration can offset their 
robustness to selected control errors.

Here, we extend the earlier standard-RB characterization by applying complementary RB protocols adapted 
from gate-based quantum computing~\cite{Magesan2011, Emerson2005} to standard and composite $X_{\pi/2}$ pulse 
implementations in the ensemble-NV sensing regime. We use 
streamlined RB (SRB) to characterize the average gate-set error and eXtended 
RB (XRB) to separate the purity-preserving character of the noise 
\cite{Harper2019,CarignanDugas2019,Wallman2015}. Sequences are benchmarked over durations shorter 
than, comparable to, and longer than the sensor coherence time \(T_2\), probing different amounts of 
accumulated error and total MW exposure.

The measurements show that the relative performance of the two pulse implementations depends on the 
sequence duration. The fitted decay and unitarity values do not show a consistent advantage for the 
composite pulses, which produce systematically larger fitted amplitudes, indicating better preservation 
of the effective fluorescence contrast. At the same time, the longer composite-pulse duration 
increases exposure to decoherence and can offset its robustness to selected control errors. To 
interpret these results, we compare the experimental data fit parameters with simulations incorporating 
SPAM errors, coherent MW miscalibration, and stochastic noise. Rather than identifying a 
unique microscopic noise model, these simulations test whether selected error mechanisms 
can reproduce changes in the fitted parameters across sequence durations relative to \(T_2\).

This work provides a practical framework for evaluating MW-control protocols in ensemble NV sensors 
in terms of the quantities most relevant to sensing: control error, purity loss, and effective 
fluorescence response. The remainder of the paper is organized as follows. 
Section \ref{sec:nv_background} describes the experimental setup, including the NV ensemble sensor and MW control architecture. 
Section~\ref{sec:theoretical_background} describes the Clifford-gate construction and the SRB and 
XRB protocols. Section~\ref{sec:Results} presents the experimental SRB and XRB results across the 
three sequence-length regimes. Section~\ref{sec:simulations} presents simulations of SPAM, 
miscalibration, and stochastic error models and compares them with the experimental parameters. 
Section~\ref{sec:discussion} discusses the implications for sensing-sequence design, and 
Section~\ref{sec:conclusion} gives a summary and outlook.

\section{Experimental Setup}\label{sec:nv_background}

\subsection{Device Description}
The experiments performed here use a compact, integrated ensemble NV 
magnetometer platform, the Quantum Demonstrator developed by SBQuantum as shown in Fig.~\ref{fig:setup}(a). 
This platform is described and characterized in
Refs.~\cite{Chakravarty2026,Chakravarty2026_2} and here we summarize the features relevant
to the present randomized-benchmarking measurements. The electronic
ground state of the negatively charged NV center is a spin triplet. Including its
interaction with the host $^{14}$N nuclear spin, the ground-state Hamiltonian is
\cite{Barry2020}
\begin{equation}
\begin{split}
\frac{H}{h} = 
\Delta S_z^2 + \gamma_e (\mathbf{B} \cdot \mathbf{S})
\;+\;
\mathbf{S} \cdot \mathbf{A} \cdot \mathbf{I}
+ P I_z^2
- \gamma_n (\mathbf{B} \cdot \mathbf{I}),
\end{split}
\label{eq:hamiltonian_NV}
\end{equation}
where $\Delta \approx 2.87$~GHz is the zero-field splitting, $\gamma_e (\mathbf{B} \cdot \mathbf{S})$ describes the Zeeman interaction with an external magnetic field $\mathbf{B}$, $\mathbf{S} \cdot \mathbf{A} \cdot \mathbf{I}$ represents the hyperfine coupling to the host $^{14}$N nuclear spin where $\mathbf{A}$ is the nuclear hyperfine tensor, $P I_z^2$ represents the nuclear quadrupole interaction, and $\gamma_n(\mathbf{B}\cdot\mathbf{I})$ represents the nuclear Zeeman interaction. Hyperfine coupling to the host $^{14}$N nucleus results in a triplet splitting of approximately 2.16~MHz on each electronic spin transition \cite{Felton2009}. In the regime explored here, this hyperfine structure plays a significant role in determining the effective MW-driven dynamics.

\subsection{Control Architecture}

\begin{figure}[t]
  \centering
    \includegraphics[width=1\linewidth]
    {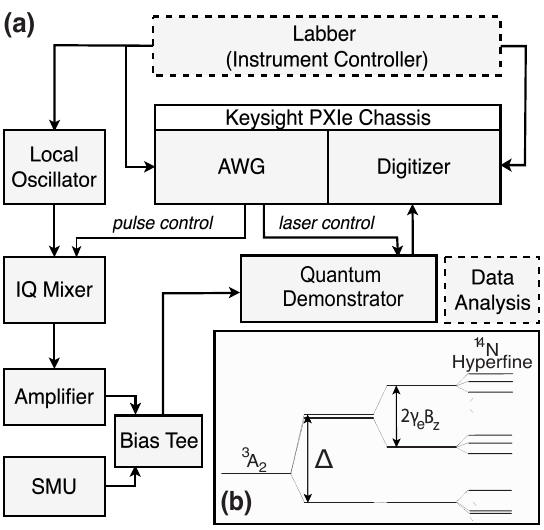}
    \caption{(a) Schematic of the experimental setup, adapted from \cite{Chakravarty2026} under the terms of the Optica Open Access Publishing Agreement. The AWG produces the MW control signals, which are upconverted using an IQ mixer driven by a local oscillator. The resulting signal is amplified and delivered to the NV ensemble inside the Quantum Demonstrator platform developed by SBQuantum. Spin-state-dependent fluorescence is collected optically and digitized using a high-speed digitizer to obtain the measured signal. (b) Energy level diagram of the ground state of the negatively charged NV center in diamond. The ground-state spin triplet ($^{3}A_{2}$) exhibits a zero-field splitting of $\Delta = 2.87$~GHz between the $m_s = 0$ and $m_s = \pm1$ states. An external bias magnetic field $B_z = 2$~mT lifts the degeneracy of the $m_s = \pm1$ levels, enabling selective MW addressing of the corresponding transitions. Optical pumping with a 532~nm green laser initializes the spin into the $m_s = 0$ state. Hyperfine coupling to the host $^{14}$N nuclear spin further splits each electronic transition into three lines separated by approximately 2.16~MHz.      
}
  \label{fig:setup}
\end{figure}

Spin preparation and readout use optical excitation, while resonant MW pulses
manipulate the ground-state spin~\cite{Doherty2013}. Each measurement pairs a shot
with the prescribed MW sequence with a reference shot in which the MW is off. We
collect the spin-dependent fluorescence for both shots and use their difference
(MW ``on'' minus MW ``off'') as the measured signal, denoted ``Signal Difference.''

The MW waveform is generated by a Keysight M3202A arbitrary waveform generator
(AWG), which produces in-phase ($I$) and quadrature ($Q$) components at an
intermediate frequency $f_{\mathrm{IF}}=100~\mathrm{MHz}$:
\begin{equation}
V_{\mathrm{AWG}}(t) = I(t)\cos(2\pi f_{\mathrm{IF}} t) + Q(t)\sin(2\pi f_{\mathrm{IF}} t),
\end{equation}
The components are upconverted by a Keysight U3022A H37 IQ mixer driven by a
Keysight PSG E8275D local oscillator, yielding a drive frequency
$f_{\mathrm{MW}}=f_{\mathrm{LO}}+f_{\mathrm{IF}}$. After amplification, the MW
signal is delivered to the NV ensemble in the Quantum Demonstrator
(Fig.~\ref{fig:setup}(a)).

\begin{figure}[htb]
  \centering
    \includegraphics[width=0.9\linewidth]
    {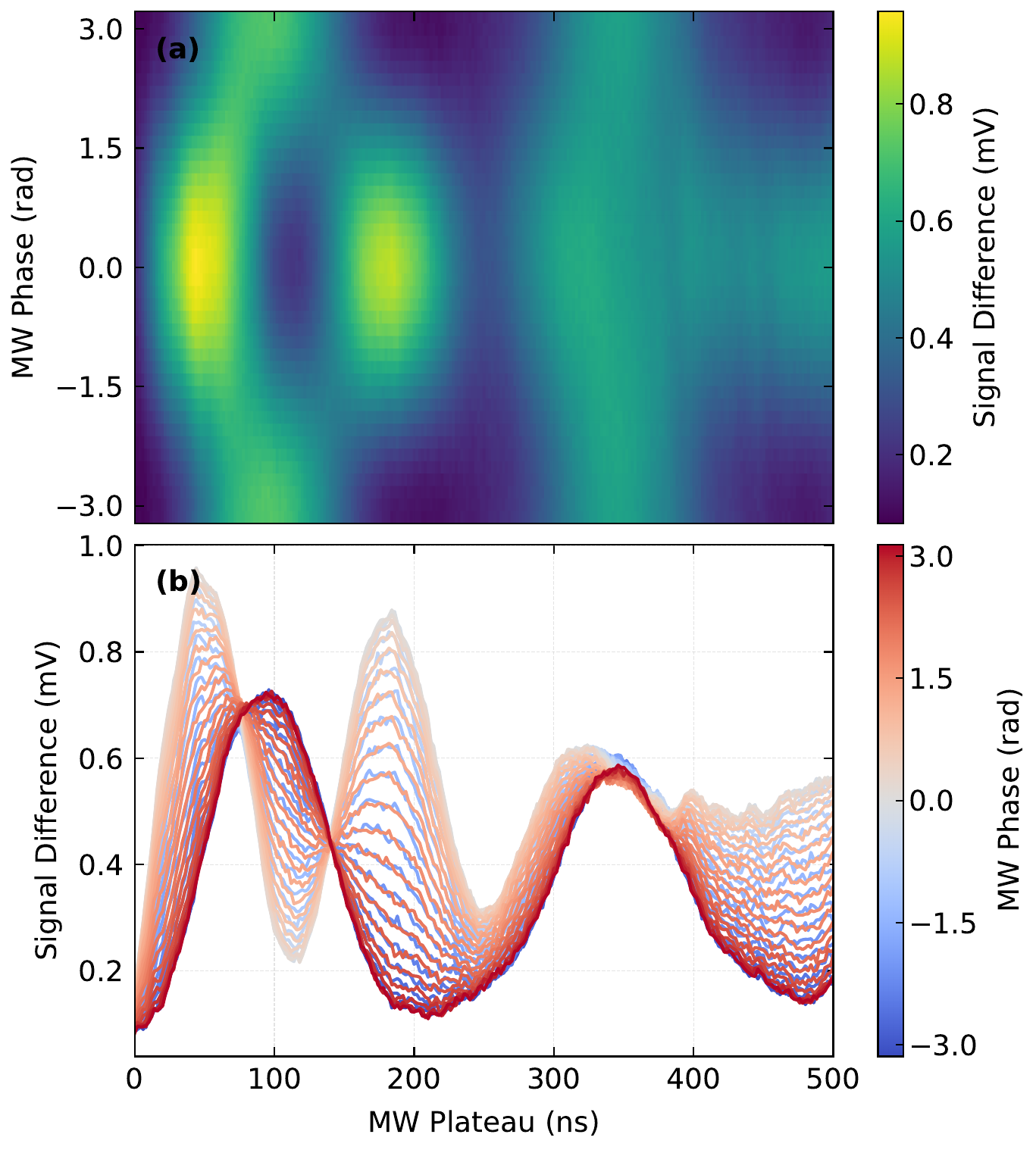}
  \caption{
    Characterization of two consecutive MW pulses.
    (a) Measured signal difference as a function of the MW-plateau duration of these two pulses and the relative phase of the second 
    pulse with respect to the first.
    (b) Slices at fixed relative phase showing the signal difference as a function of MW-plateau duration.
    The phase-independent nodes occur at a nonzero signal difference, indicating that two consecutive nominal \(\pi\) pulses do not 
    return the ensemble to its initial state.
  }
  \label{fig:all_xy_signal_difference_combined}
\end{figure}

Pulse phases are controlled coherently, so the phase difference between successive
pulses sets their relative rotation axes. Imperfections in the IQ chain, including
gain imbalance and quadrature-phase error, can therefore produce systematic
deviations from the intended rotations. The ensemble response to two consecutive MW pulses is shown in
Fig.~\ref{fig:all_xy_signal_difference_combined}. Its phase-independent nodes
occur at a nonzero signal difference, indicating that two nominal \(\pi\)
pulses do not perfectly return the ensemble to its initial state.

The maximum Rabi frequency that can be applied is approximately $3~\mathrm{MHz}$, which is on the same scale as the
$^{14}$N hyperfine splitting. Consequently, the applied MW can drive the
hyperfine-resolved transitions with different detunings, and inhomogeneous
broadening gives the ensemble a distribution of effective rotations. Together
with phase-control errors, these effects can tilt the rotation axes away from the
intended transverse axes. Repeating such operations in a pulse sequence can
accumulate coherent errors, motivating the benchmarking of the implemented
control rather than idealized single-axis rotations.

\section{Randomized Benchmarking of MW control}\label{sec:theoretical_background}

This section describes the RB characterization of the standard and composite MW pulse implementations in the 
ensemble NV magnetometer\cite{Chakravarty2026_2}. RB estimates the average performance of a gate set by 
applying random sequences of Clifford operations of increasing length and measuring the resulting survival 
response \cite{Emerson2005,Magesan2011}. The goal here is to evaluate the operational performance of the 
magnetometer under repeated MW control pulses.

The 24 single-qubit Clifford gates are synthesized using two applications of a
calibrated \(X_{\pi/2}\) primitive, interleaved with virtual \(R_z\) rotations
(ZXZXZ). These \(Z\) rotations update the MW phase reference, changing the
rotation axis of the following pulse without adding a physical pulse. The phase
updates are chosen so that the two fixed \(X_{\pi/2}\) rotations combine to
implement the desired Clifford; the full angle construction is given in
Ref.~\cite{Chakravarty2026_2}.

The standard \(X_{\pi/2}\) primitive is a single rectangular MW pulse. The
composite primitive implements the same net rotation using two equal-duration
segments with opposite MW amplitudes, followed by a wait interval. The
segments are calibrated to reduce rotation errors associated with the NV
hyperfine structure; the composite pulse takes 174~ns, compared with 54~ns for
the standard pulse \cite{Chakravarty2026_2}.

The same ZXZXZ gate-construction procedure was used for both the standard and composite pulse implementations. Therefore, differences in the 
RB results reflect differences in the implemented pulse sequences and their response to the ensemble environment, 
rather than differences in the logical Clifford-gate construction. The RB measurements 
therefore probe the effective performance of the compiled control and readout system.


\begin{table}[htb]
\centering
\caption{RB measurement conditions for standard and composite pulse
implementations. The regimes are defined by the number of logical
Clifford operations. Each sequence duration is calculated as
\(2t_{\pi/2}(m+1)\), where \(m\) is the circuit length,
\(t_{\pi/2}=54~\mathrm{ns}\) for the standard primitive and
\(174~\mathrm{ns}\) for the composite primitive, and the additional
Clifford represents the final inversion operation.}
\label{tab:rb_conditions}
\small
\setlength{\tabcolsep}{2pt}
\begin{tabular}{llcc}
\hline
Pulse & Regime & Circuit Length & Duration ($\mu$s) \\
\hline
Standard & Short (1)
& \makecell{[4,5,6,8,10]}
& 0.54--1.188 \\

& Intermediate (2)
& \makecell{[4,5,7,10,14,\\18,25]}
& 0.54--2.808 \\

& Long (3)
& \makecell{[4,5,7,9,11,\\14,19,24,31,40]}
& 0.54--4.428 \\
\hline
Composite & Short (1)
& \makecell{[4,5,6,8,10]}
& 1.740--3.828 \\

& Intermediate (2)
& \makecell{[4,5,7,10,14,\\18,25]}
& 1.740--9.048 \\

& Long (3)
& \makecell{[4,5,7,9,11,\\14,19,24,31,40]}
& 1.740--14.268 \\
\hline
\end{tabular}
\end{table}

Prior Ramsey and spin-echo characterization of this sensor yielded \(T_2^*\approx1~\mu\mathrm{s}\) and
\(T_2\approx11~\mu\mathrm{s}\), respectively \cite{Chakravarty2026,Chakravarty2026_2}. The standard and
composite pulse implementations were benchmarked over three sequence-length regimes, defined by the number
of logical Clifford operations and classified relative to \(T_2\). The longest composite sequence in the
short and intermediate regimes remains below \(T_2\), whereas the long-regime composite sequences extend
beyond it. Because a composite Clifford operation contains more physical MW pulses than a standard Clifford
operation, the composite circuits have longer total durations at the same nominal circuit length. The
sequence lengths and total duration ranges are listed in Table~\ref{tab:rb_conditions}.

\subsection{Streamlined Randomized Benchmarking (SRB)}
SRB \cite{Harper2019} is a variant of RB designed to estimate the average 
performance of a gate set while reducing the number of fitted parameters. Unlike conventional RB, SRB includes 
a final random Pauli operation after the sequence inversion. This final randomization sets the expected 
asymptotic behavior of the survival response and reduces the number of parameters that must be fitted.

Under the idealized assumptions of an effective two-level system subject to 
time-independent, Markovian noise, the averaged SRB response is modeled as
\begin{equation}
    S(m)=A_{\mathrm{SRB}}p^m,
    \label{eq:srb_fit}
\end{equation}
where \(m\) is the Clifford sequence length. The fitted amplitude \(A_{\mathrm{SRB}}\) is determined by state-preparation and measurement 
(SPAM) errors and by the final random Pauli operation and has a value of unity under ideal conditions. 
Hence under realistic experimental conditions, \(A_{\mathrm{SRB}}\) is affected by experimental imperfections such as 
SPAM errors, detector inefficiencies, and other sources of noise. The decay parameter \(p\) 
describes the survival-response decay; larger \(p\) corresponds to slower decay and therefore smaller average error under the assumptions 
of the model. The SRB analysis also returns $e_F$ which gives the average infidelity of the effective gate set. 

SRB is robust to SPAM errors and provides an estimate of the average gate 
infidelity, but the survival decay alone does not identify whether the dominant 
error is due to coherent or incoherent errors. These two error types can produce 
different dependences of the measured response on sequence length, motivating an 
additional characterization of the noise.

\subsection{Extended Randomized Benchmarking (XRB)}

To obtain additional information about the character of the error, XRB \cite{CarignanDugas2019,Wallman2015} 
was performed. XRB estimates the unitarity \(u\) of the effective noise channel. The unitarity quantifies how much the noise preserves 
the purity of an initially pure state: an ideal unitary error has \(u=1\), while non-unitary or incoherent noise reduces \(u\).

For every sequence length, XRB prepares the three Pauli eigenstates associated with the \(X\), \(Y\), and \(Z\) bases. 
Under the idealized assumptions of XRB, the purity-related response is modeled as
\begin{equation}
    P(m)=A_{\mathrm{XRB}}u^m,
    \label{eq:xrb_fit}
\end{equation}
where \(m\) is the Clifford sequence length. The fitted amplitude \(A_{\mathrm{XRB}}\) is an effective amplitude of the purity-related 
response. The unitarity \(u\) quantifies the purity-preserving character of the effective noise. Comparing \(p\) 
and \(u\) can tell whether the effective error is dominated by coherent miscalibration or incoherent stochastic noise. 
The XRB analysis also returns an effective stochastic-error estimate \(e_S\). When XRB is run in combination with SRB, 
we can also determine the coherent-error estimate $e_U$, such that $e_U = e_F - e_S$ \cite{Wallman2018,CarignanDugas2018}. 

The quantities \(e_S\) and \(e_U\) are model-dependent estimates and their comparison with \(e_F\) 
indicates whether the effective error is consistent with a coherence-preserving or with a purity-destroying 
process \cite{Wallman2015,CarignanDugas2019}. This assumes that the effective noise can be 
approximated by a time-independent channel. 


\section{Experimental Results}\label{sec:Results}

\begin{table*}[htb]
    \caption{Experimental SRB and XRB fitted parameters for the standard and composite pulse implementations. 
    The columns report the SRB process infidelity $e_F$, SRB decay parameter $p$, SRB amplitude $A_{\mathrm{SRB}}$, XRB 
    coherent-error estimate $e_U$, XRB stochastic-error estimate $e_S$, XRB unitarity $u$, and XRB amplitude $A_{\mathrm{XRB}}$. 
    Values in parentheses are the corresponding fit uncertainties reported by True-Q. The sequence-length regimes (1,2, or 3) are defined in Table~\ref{tab:rb_conditions}. 
    The primary fitted parameters $A_{\mathrm{SRB}}$, $p$, $A_{\mathrm{XRB}}$, and $u$ are shown graphically in 
    Fig.~\ref{fig:rb_primary_fit_parameters}, and the derived error estimates are shown in Fig.~\ref{fig:rb_derived_error_estimates}.}
    \centering
    \begin{tabular}{|c|c|c|c|c|c|c|c|c|}
        \hline
        Pulse & $e_F$ & $p$ & $A_{\text{SRB}}$ &
        $e_U$ & $e_S$ & $u$ & $A_{\text{XRB}}$ \\
        \hline
        Standard 1 & 1.8e-2(2.0e-2)  & 9.8e-1(2.6e-2) & 2.8e-1(5.3e-2) & 1.5e-3(2.1e-2) & 1.6e-2(7.8e-3) & 9.6e-1(2.0e-2) & 3.5e-1(5.5e-2) \\
        \hline
        Standard 2 & 3.9e-2(9.5e-3)  & 9.5e-1(1.3e-2) & 3.4e-1(4.6e-2) & 2.8e-2(9.7e-3) & 1.0e-2(2.1e-3) & 9.7e-1(5.6e-3) & 4.0e-1(3.1e-2) \\
        \hline
        Standard 3 & 2.7e-2(5.2e-3)  & 9.6e-1(6.9e-3) & 3.2e-1(3.0e-2) & 1.6e-2(5.3e-3) & 1.1e-2(1.1e-3) & 9.7e-1(2.9e-3) & 3.0e-1(1.7e-2) \\
        \hline
        Composite 1 & 6.3e-2(1.7e-2)  & 9.2e-1(2.3e-2) & 5.1e-1(8.2e-2) & 2.9e-2(1.8e-2) & 3.5e-2(6.6e-3) & 9.1e-1(1.7e-2) & 5.6e-1(7.3e-2) \\
        \hline
        Composite 2 & 4.8e-2(8.1e-3)  & 9.4e-1(1.1e-2) & 4.6e-1(5.1e-2) & 3.2e-2(8.4e-3) & 1.7e-2(2.1e-3) & 9.6e-1(5.6e-3) & 4.1e-1(2.9e-2) \\
        \hline
        Composite 3 & 3.0e-2(4.2e-3)  & 9.6e-1(5.6e-3) & 3.6e-1(3.2e-2) & 1.5e-2(4.3e-3) & 1.4e-2(1.0e-3) & 9.6e-1(2.7e-3) & 4.2e-1(2.4e-2) \\
        \hline
    \end{tabular}
    \label{tab:rb_fit_values}
\end{table*}

The circuits were generated and the data were analyzed using True-Q \cite{Beale2020}. Here 
a circuit refers to a collection of ZXZXZ decomposed Clifford sequence for a given sequence length. For 
\(N_{\mathrm{cycles}}\) sequence lengths and \(N_{\mathrm{circuits}}\) random circuits per length, 
the SRB collection contained \(N_{\mathrm{cycles}}N_{\mathrm{circuits}}\) circuits, while the XRB 
collection contained \(3N_{\mathrm{cycles}}N_{\mathrm{circuits}}\) circuits. 
The XRB collection contains three times as many circuits since each Clifford 
sequence is prepared in the (X), (Y), and (Z) Pauli eigenbases. The XRB circuits were 
appended to the SRB collection, and the combined collection was run and fitted as a single experiment. 
We used \(N_{\mathrm{circuits}}=60\) for every sequence length and averaged each measurement over 5000 shots.

\begin{figure}[htb]
  \centering
    \includegraphics[width=1\linewidth]
    {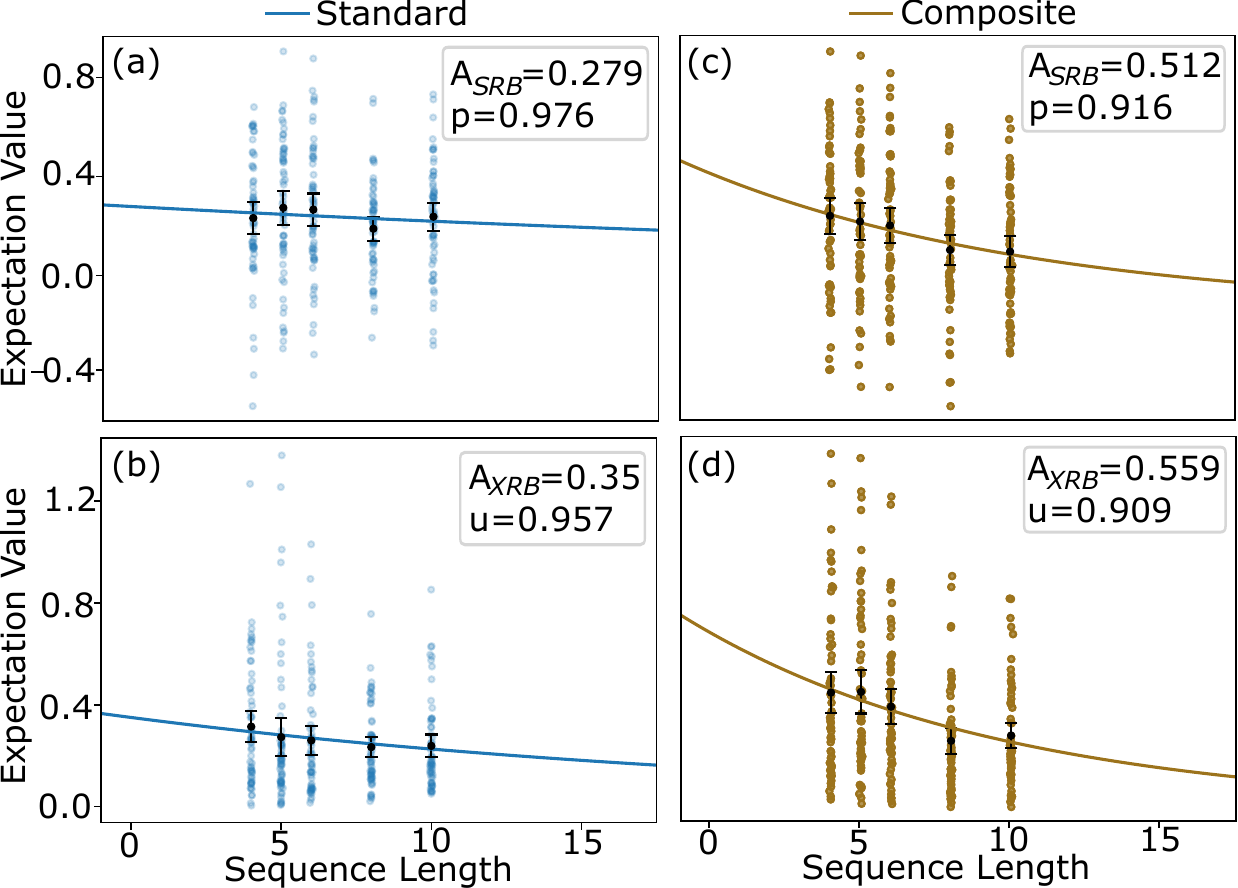}
  \caption{
    SRB and XRB measurements for the standard and composite pulse implementations in the short sequence-length regime,
    for which the longest sequence duration is much less than the \(T_2\) time.
    The sequence lengths range from 4 to 10 logical Clifford operations, corresponding to maximum total durations 
    of \(1.188~\mu\mathrm{s}\) for the standard implementation and \(3.828~\mu\mathrm{s}\) for the composite 
    implementation.
    (a) SRB results for the standard pulse.
    (b) XRB results for the standard pulse.
    (c) SRB results for the composite pulse.
    (d) XRB results for the composite pulse.
  }
  \label{fig:exp_case1}
\end{figure}

\begin{figure}[htb]
  \centering
    \includegraphics[width=1\linewidth]
    {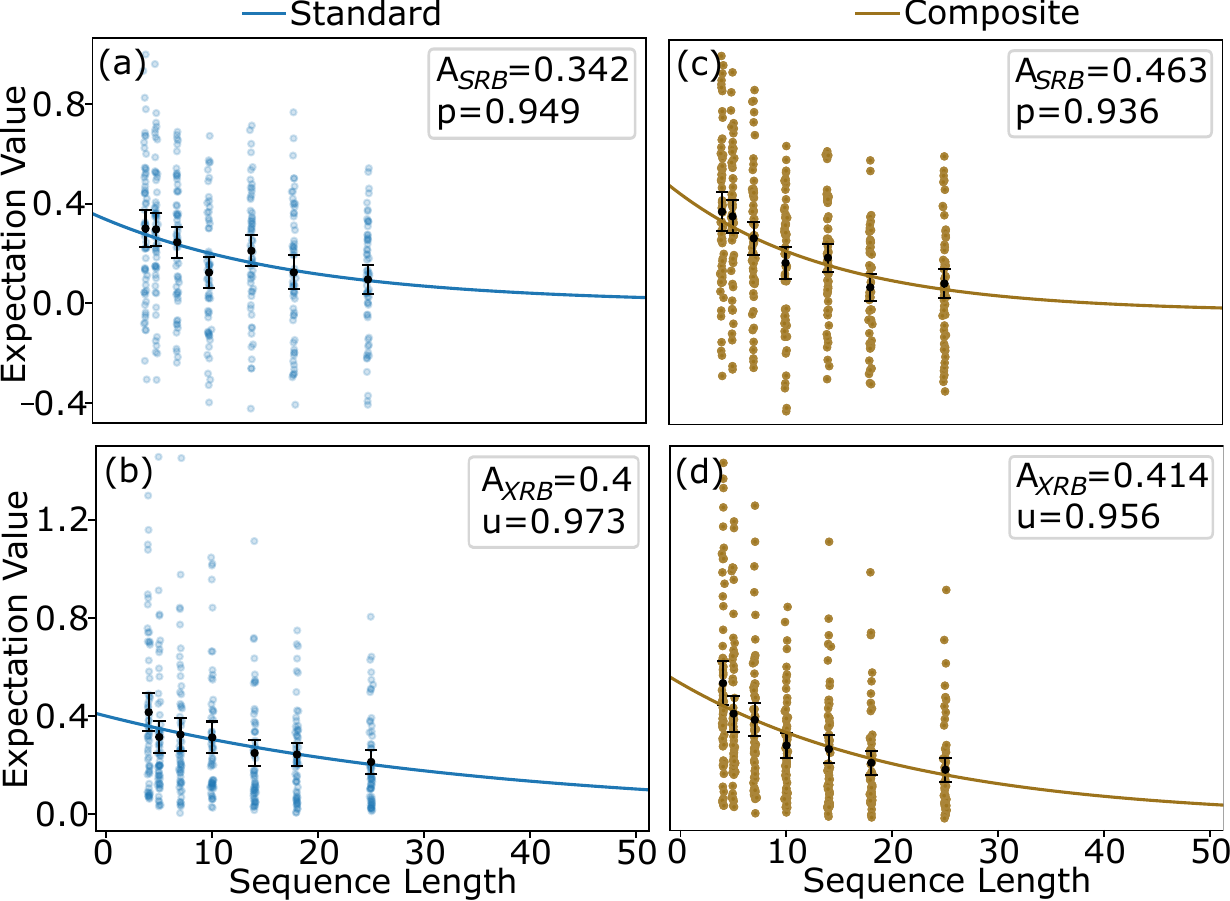}
  \caption{
    SRB and XRB measurements for the standard and composite pulse implementations in the intermediate sequence-length 
    regime, for which the longest sequence duration is comparable to but less than the \(T_2\) time.
    The sequence lengths range from 4 to 25 logical Clifford operations, corresponding to maximum total durations 
    of \(2.808~\mu\mathrm{s}\) for the standard implementation and \(9.048~\mu\mathrm{s}\) for the composite 
    implementation.
    (a) SRB results for the standard pulse.
    (b) XRB results for the standard pulse.
    (c) SRB results for the composite pulse.
    (d) XRB results for the composite pulse.
  }
  \label{fig:exp_case2}
\end{figure}

\begin{figure}[htb]
  \centering
    \includegraphics[width=1\linewidth]
    {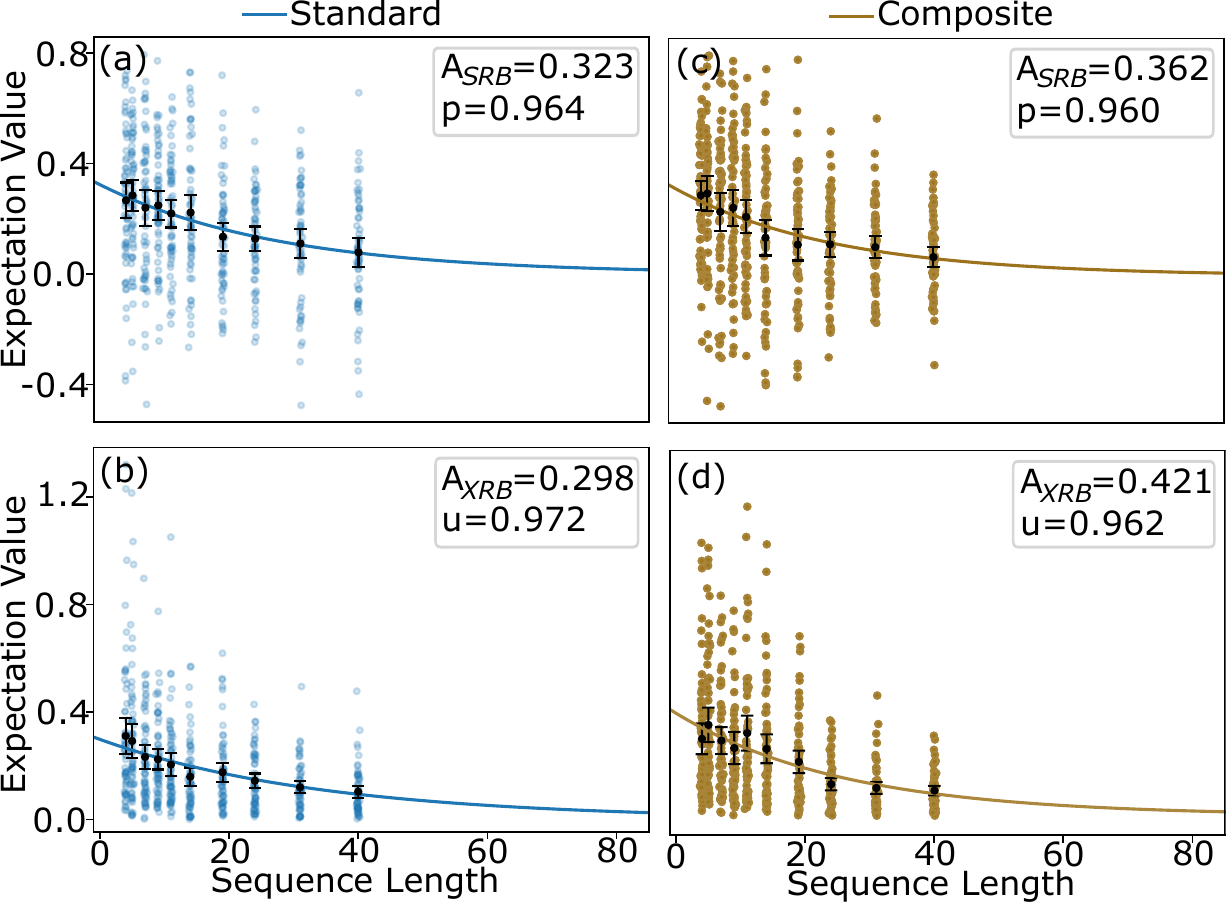}
  \caption{
    SRB and XRB measurements for the standard and composite pulse implementations in the 
    regime for which the longest sequence duration exceeds the \(T_2\) time.
    The sequence lengths range from 4 to 40 logical Clifford operations, corresponding to maximum total 
    durations of \(4.428~\mu\mathrm{s}\) for the standard implementation and \(14.268~\mu\mathrm{s}\) for the 
    composite implementation.
    (a) SRB results for the standard pulse.
    (b) XRB results for the standard pulse.
    (c) SRB results for the composite pulse.
    (d) XRB results for the composite pulse.
  }
  \label{fig:exp_case3}
\end{figure}

The measured SRB and XRB responses for the short, intermediate, and long
sequence-length regimes defined in Table~\ref{tab:rb_conditions} are shown in
Figs.~\ref{fig:exp_case1}--\ref{fig:exp_case3}.
Before fitting, the fluorescence signal showed a linear baseline trend with sequence length.
We removed this trend using a first-order baseline correction.
Since higher signal values indicate a larger dark-state population, this drift suggests that optical 
initialization and readout require further optimization to maintain a consistent initial state and readout 
contrast. The drift may arise from instabilities in the optical excitation and detection system. 
Possible sources include fluctuations in laser power, temperature-induced shifts of the optical transition, 
incomplete initialization and photodetector baseline drift \cite{Li2023}. 

\begin{figure*}[htb]
\centering
\includegraphics[width=1\textwidth]{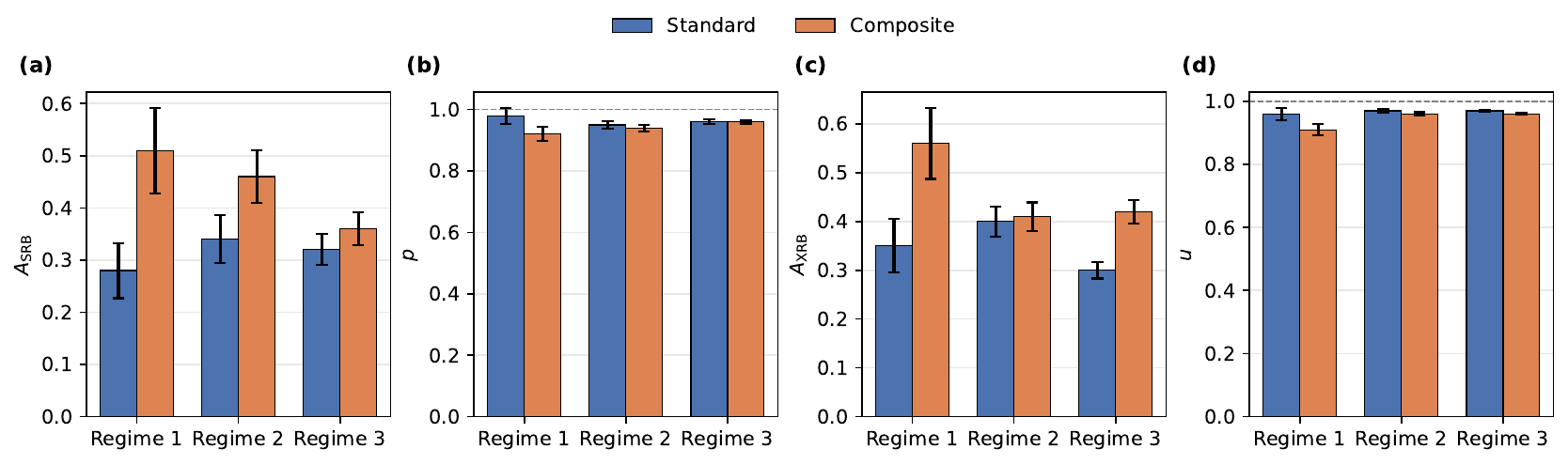}
\caption{Fitted SRB and XRB parameters for the standard and composite pulse implementations.
(a) SRB amplitude $A_{\mathrm{SRB}}$, (b) SRB decay parameter $p$, (c) XRB amplitude $A_{\mathrm{XRB}}$, and (d) XRB unitarity $u$.
The groups labelled Regime 1, Regime 2, and Regime 3 correspond, respectively, to 
the short (4--10 Clifford operations), intermediate (4--25 Clifford operations), and 
long (4--40 Clifford operations) regimes defined in Table~\ref{tab:rb_conditions}.
Error bars represent the fitted-parameter uncertainties.
The dashed lines in (b) and (d) indicate the ideal values $p=1$ and $u=1$.
The composite pulse has systematically larger fitted amplitudes than the standard pulse, but it does not consistently exhibit larger $p$ or $u$.
}
\label{fig:rb_primary_fit_parameters}
\end{figure*}

The fitted parameters corresponding to the measured SRB and XRB responses are summarized in Figs.~\ref{fig:rb_primary_fit_parameters} and~\ref{fig:rb_derived_error_estimates}, 
and Table~\ref{tab:rb_fit_values}. The fit parameters can be interpreted as effective 
operational descriptors of the system. Since the composite implementation has a longer total duration 
at a given Clifford length, the comparison is made at equal logical circuit length rather than equal 
elapsed time.

\subsection{SRB Results}
The SRB results are summarized by the fitted amplitude \(A_{\mathrm{SRB}}\) and decay parameter \(p\), shown in 
Figs.~\ref{fig:rb_primary_fit_parameters}(a) and (b) respectively. For the shortest sequence-length regime, the composite pulse has 
a smaller fitted \(p\) than the standard pulse, indicating a faster decay 
of the SRB response. In the intermediate regime, the composite pulse also has a slightly smaller \(p\) than the standard pulse. 
In the longest regime, the two implementations have similar fitted \(p\) values within their uncertainties. Therefore, the SRB decay 
parameter does not show a universal improvement for the composite pulse.

The fitted SRB amplitude \(A_{\mathrm{SRB}}\) is systematically larger for the composite pulse. The largest 
difference occurs in the short regime, where the composite amplitude exceeds the standard 
amplitude by approximately 0.23. The larger \(A_{\mathrm{SRB}}\) values indicate that the composite implementation 
retains a larger effective fluorescence contrast in the randomized sequences. This indicates a more favorable 
response to SPAM imperfections, which could be beneficial for sensing sequences. SPAM errors introduce systematic bias \cite{Khan2024} 
and contrast loss which can overestimate the background noise or mask subtle external magnetic-field signals. 

\subsection{XRB Results}
The XRB results are summarized by the fitted amplitude \(A_{\mathrm{XRB}}\) and unitarity \(u\), shown in
Figs.~\ref{fig:rb_primary_fit_parameters}(c) and (d), respectively.
The fitted values show higher unitarity for the standard pulse than for the
composite pulse by approximately 0.05, 0.01, and 0.01 in the short,
intermediate, and long regimes, respectively. Fit uncertainties are largest in
the short regime and smaller in the intermediate and long regimes. We have not
established whether these differences are statistically significant.
These results indicate that the composite implementation 
does not uniformly improve the purity-preserving character for cumulative pulses longer than the $T_2^*$ duration. 

The XRB amplitude \(A_{\mathrm{XRB}}\) is, however, systematically larger for the composite pulse, similar to what 
was observed for \(A_{\mathrm{SRB}}\). As with \(A_{\mathrm{SRB}}\), the larger \(A_{\mathrm{XRB}}\) values indicate 
that the composite implementation retains a larger effective contrast in the measurement. Together with the 
SRB result, this supports that the composite pulses are less sensitive to certain SPAM imperfections.

\begin{figure*}[htb]
\centering
\includegraphics[width=0.8\textwidth]{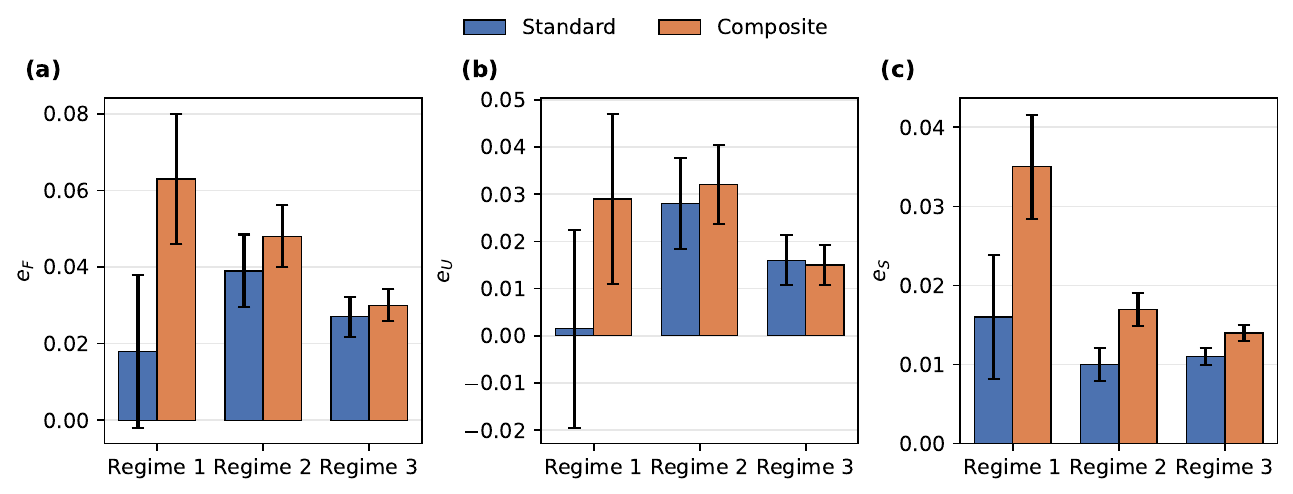}
\caption{
Derived SRB and XRB error estimates for the standard and composite pulse implementations.
(a) SRB process infidelity $e_F$, (b) XRB coherent-error estimate $e_U$, and (c) XRB stochastic-error estimate $e_S$.
The groups labelled Regime 1, Regime 2, and Regime 3 correspond, respectively, to 
the short (4--10 Clifford operations), intermediate (4--25 Clifford operations), 
and long (4--40 Clifford operations) regimes defined in Table~\ref{tab:rb_conditions}.
Error bars represent the fitted-parameter uncertainties.
}
\label{fig:rb_derived_error_estimates}
\end{figure*}

The derived error estimates are shown in Fig.~\ref{fig:rb_derived_error_estimates}. For \(e_F\), 
\(e_U\), and \(e_S\) values, the composite pulse has larger fitted values than the standard pulse in the 
short and intermediate regimes. In the long regime, the two implementations have similar fitted values 
within their uncertainties. This non-monotonic behavior should not be interpreted 
as evidence that longer circuits are physically better. It may reflect statistical uncertainty in the fit or the fact that each regime is 
summarized by a single fitted decay parameter that does not capture the full behavior of the NV ensemble. 

These fit values suggest that the composite implementation does not uniformly reduce 
either the coherent or incoherent contribution to the fitted error. For the standard pulse in the short
regime, the uncertainty in \(e_F\) (Fig.~\ref{fig:rb_derived_error_estimates}(a)) is 
comparable to its central value, while the uncertainty in \(e_U\) (Fig.~\ref{fig:rb_derived_error_estimates}(b))
exceeds its central value and its symmetric uncertainty interval extends below zero. This does not imply
a physically negative coherent error; rather, \(e_U\) is not resolved from zero within the fit uncertainty.
The uncertainty in \(e_F\) likewise indicates that this short-regime estimate is not well constrained by
the fit. These uncertainties motivate considering an alternative benchmarking approach that accounts for
the full dynamics of the NV ensemble.


\section{Simulations}\label{sec:simulations}

The experimental SRB and XRB parameters are effective descriptors of the ensemble-control process and do not 
uniquely identify the underlying microscopic error mechanisms. To illustrate how different error mechanisms 
affect the fitted parameters, selected simulations were compared with the experimental results.

The simulations were performed using True-Q~\cite{Beale2020} for the standard and composite pulse implementations. They 
used a simplified two-level system without hyperfine structure or other complex interactions. The standard and 
composite \(X_{\pi/2}\) primitives were modeled using pulse durations of 54 ns and 174 ns, respectively corresponding to the 
experimental pulse durations~\cite{Chakravarty2026_2}. Here, 
we consider representative simulations for the short sequence-length regime under \(T_2\)-type dephasing.

Using homogeneous \(T_2\) decoherence instead of inhomogeneous \(T_2^*\) decoherence is motivated by the randomized 
structure of the benchmarking sequences. Random Clifford operations effectively average the action of slowly 
varying, quasi-static detuning-like errors over the different axes, reducing their impact on the measured 
benchmarking decay, making the homogeneous dephasing model a useful first approximation for interpreting the 
effective noise in the benchmarked gate set.

\subsection{Simulation Analysis}

All simulations used the same circuit collections as the experimental data and were analyzed using the 
same SRB and XRB fitting procedure. Each simulation was performed with 200 shots per circuit. For each 
simulation, the seven fitted quantities \(A_{\mathrm{SRB}}\), \(A_{\mathrm{XRB}}\), \(p\), \(u\), 
\(e_F\), \(e_U\), and \(e_S\), their uncertainties were recorded.

The agreement between a simulated fitted parameter and the corresponding experimental value was 
quantified by the squared residual,
\begin{equation}
    r =
    \left(
    \theta_{\mathrm{sim}}
    -
    \theta_{\mathrm{exp}}
    \right)^2,
    \label{eq:simulation_residual}
\end{equation}
where \(\theta_{\mathrm{sim}}\) and \(\theta_{\mathrm{exp}}\) are the simulated and experimental values 
of a fitted parameter. The residual was calculated separately for each fitted parameter.

Fits returning a zero fitted value or zero uncertainty were identified as failed and excluded from the analysis. To prevent unreliable fits from 
dominating the comparison, points with unusually large fitting uncertainty were also removed using 
a median-absolute-deviation criterion \cite{Leys2013}. A point was removed if its fitting uncertainty, $\sigma_i$, exceeded
\begin{equation}
    \sigma_i >
    \mathrm{median}(\{\sigma_j\})
    + k\,\mathrm{MAD}(\{\sigma_j\}),
\end{equation}
where $\{\sigma_j\}$ denotes the distribution of fitting uncertainties across all valid simulation points for the same 
fitted parameter. For the SPAM, miscalibration, and stochastic simulations, fits with uncertainties exceeding this threshold 
were excluded using $k=11$. In addition, for the stochastic simulations, isolated discontinuities in the fitted-parameter 
sweep were identified using the same criterion applied to differences between neighboring points, with $k=7$.

\subsection{Simulated Error Models}

\begin{figure}[htb]
  \centering
    \includegraphics[width=1\linewidth]
    {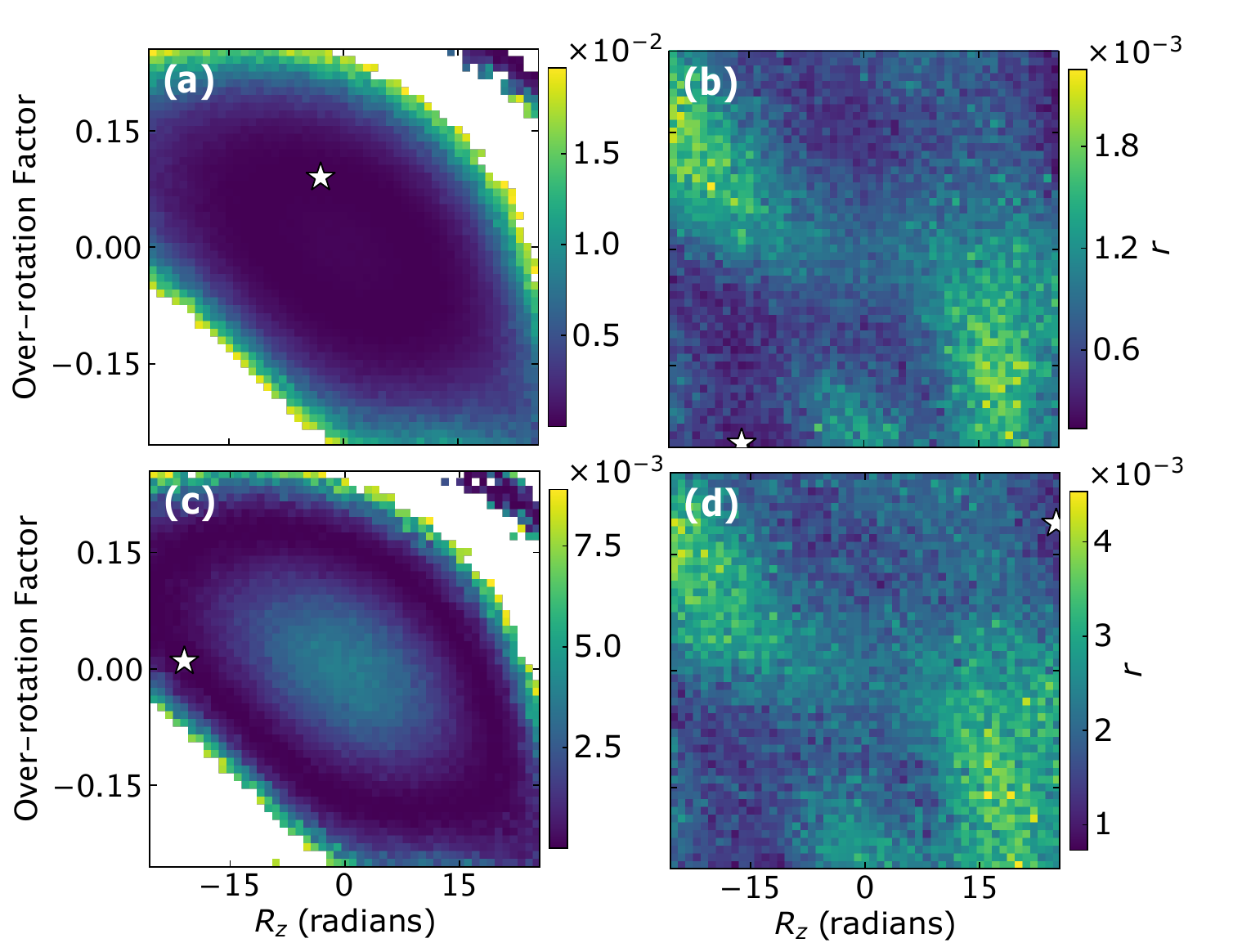}
  \caption{ Residual maps for the miscalibration simulations in the short sequence-length regime.
    (a) Standard-pulse \(p\).
    (b) Standard-pulse \(u\).
    (c) Composite-pulse \(p\).
    (d) Composite-pulse \(u\).
    Each panel shows the squared residual between the simulated and experimental fitted parameter.
    White star marks the minimum-residual points.}
  \label{fig:V7_V13_case1_T2_calibration_1}
\end{figure}

\begin{figure}[htb]
  \centering
    \includegraphics[width=1\linewidth]
    {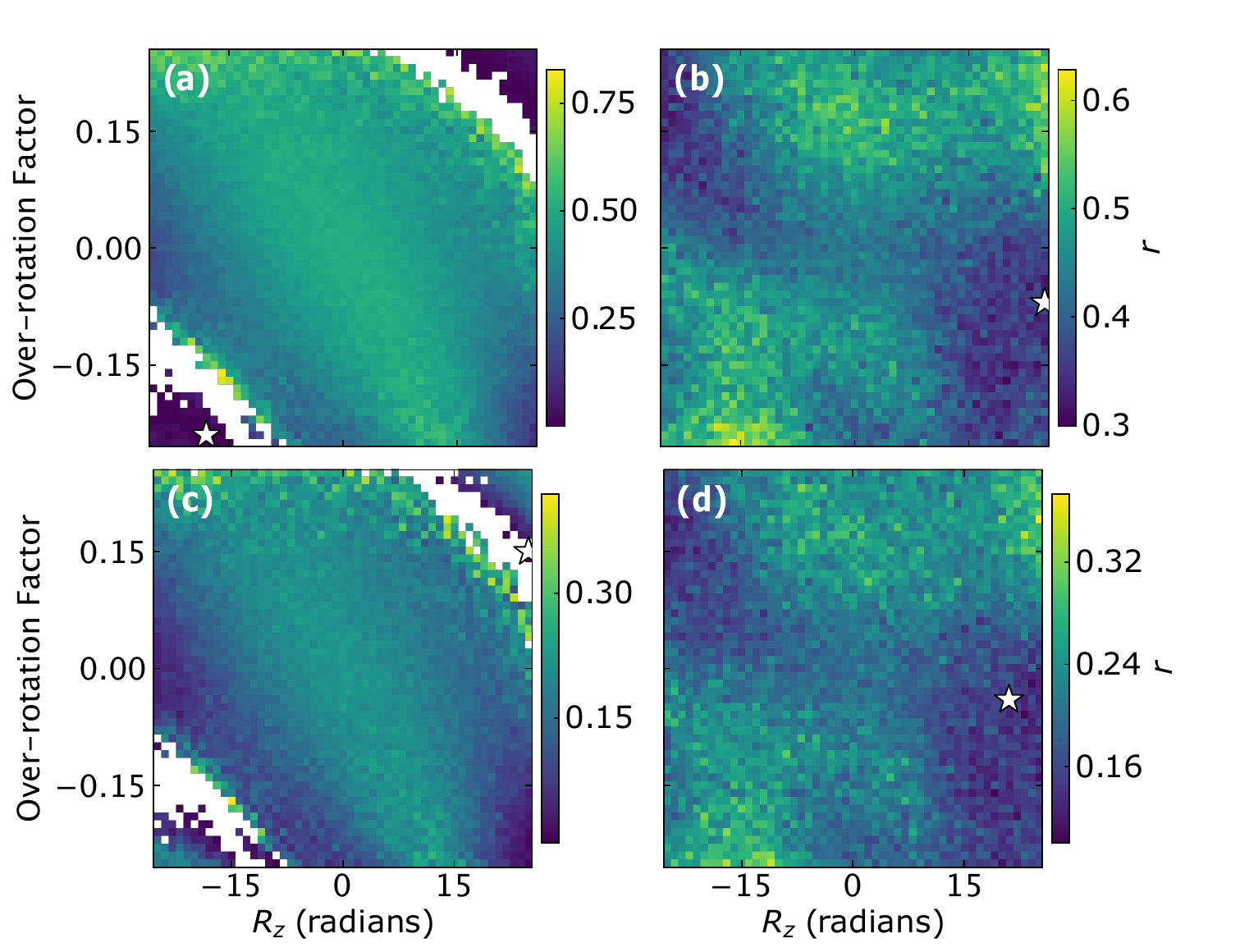}
    \caption{
    Residual maps for the miscalibration simulations in the short sequence-length regime.
    (a) Standard-pulse \(A_{\mathrm{SRB}}\).
    (b) Standard-pulse \(A_{\mathrm{XRB}}\).
    (c) Composite-pulse \(A_{\mathrm{SRB}}\).
    (d) Composite-pulse \(A_{\mathrm{XRB}}\).
    Each panel shows the squared residual between the simulated and experimental fitted parameter.
    White star marks the minimum-residual points.
  }
  \label{fig:V7_V13_case1_T2_calibration_2}
\end{figure}

\begin{figure*}[htb]
  \centering
    \includegraphics[width=0.7\linewidth]
    {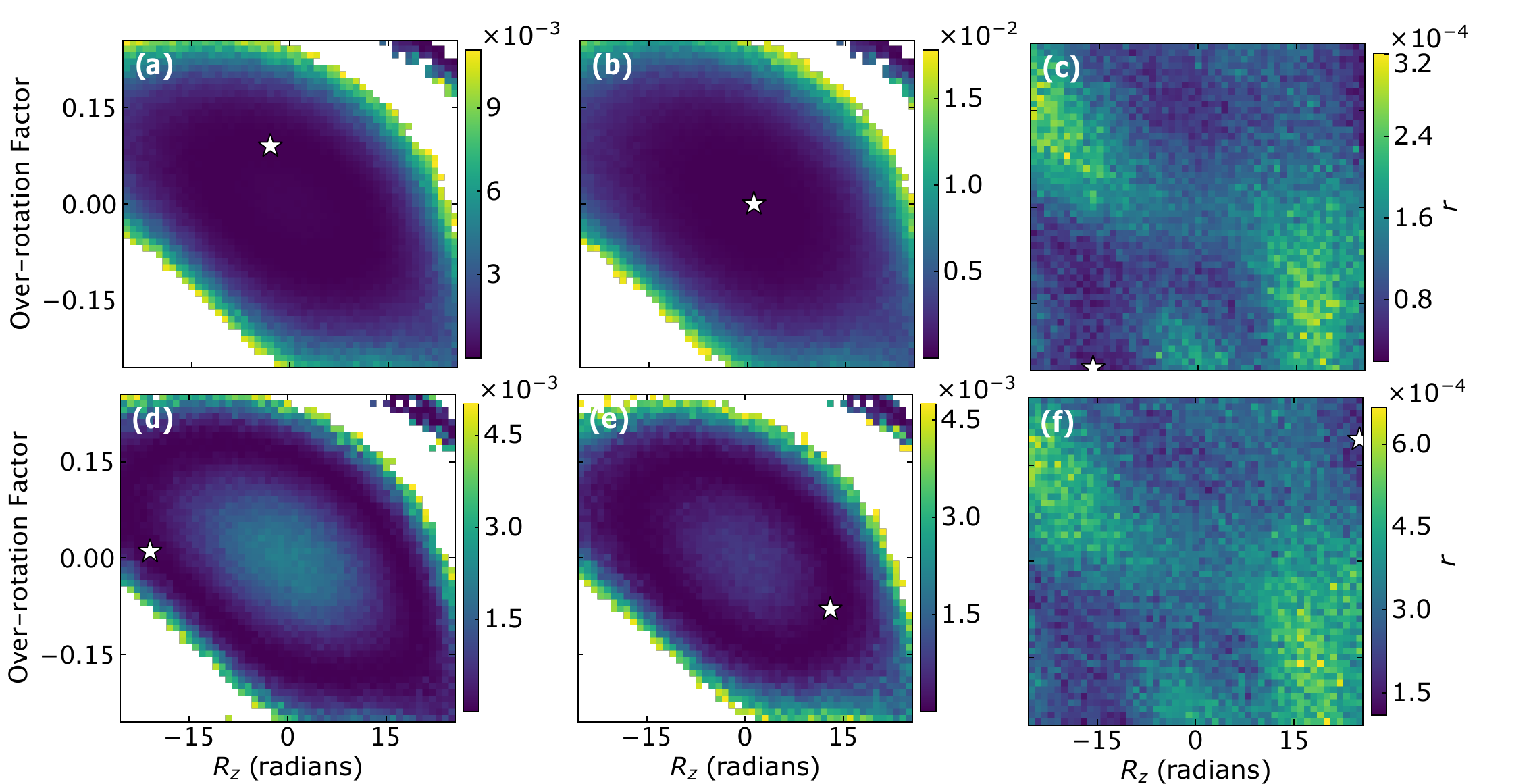}
  \caption{
    Residual maps for the miscalibration simulations in the short sequence-length regime.
    (a) Standard-pulse \(e_F\).
    (b) Standard-pulse \(e_U\).
    (c) Standard-pulse \(e_S\).
    (d) Composite-pulse \(e_F\).
    (e) Composite-pulse \(e_U\).
    (f) Composite-pulse \(e_S\).
    Each panel shows the squared residual between the simulated and experimental fitted parameter.
    White star marks the minimum-residual points.
  }
  \label{fig:V7_V13_case1_T2_calibration_3}
\end{figure*}

Figures~\ref{fig:V7_V13_case1_T2_SPAM}--\ref{fig:V7_V13_case1_T2_stochastic_3} show the squared residuals 
between the simulated and experimental fitted parameters. The simulations were organized into three error 
families: SPAM, miscalibration, and stochastic. These comparisons illustrate which error mechanisms can 
plausibly account for the observed fitted parameters. 

\subsubsection{State Preparation and Measurement}

The SPAM simulations varied the state-preparation and readout errors while keeping the gate and decoherence 
models fixed. These simulations test whether differences in the fitted parameters can arise from preparation 
and readout imperfections alone. The preparation and readout errors were defined as the probability of a 
state flip during preparation or readout, respectively, and were varied independently. A two-dimensional 
sweep of preparation and readout errors from 0 to 0.4 was performed, with 41 points in each dimension.

\begin{figure}[htb]
  \centering
    \includegraphics[width=1\linewidth]
    {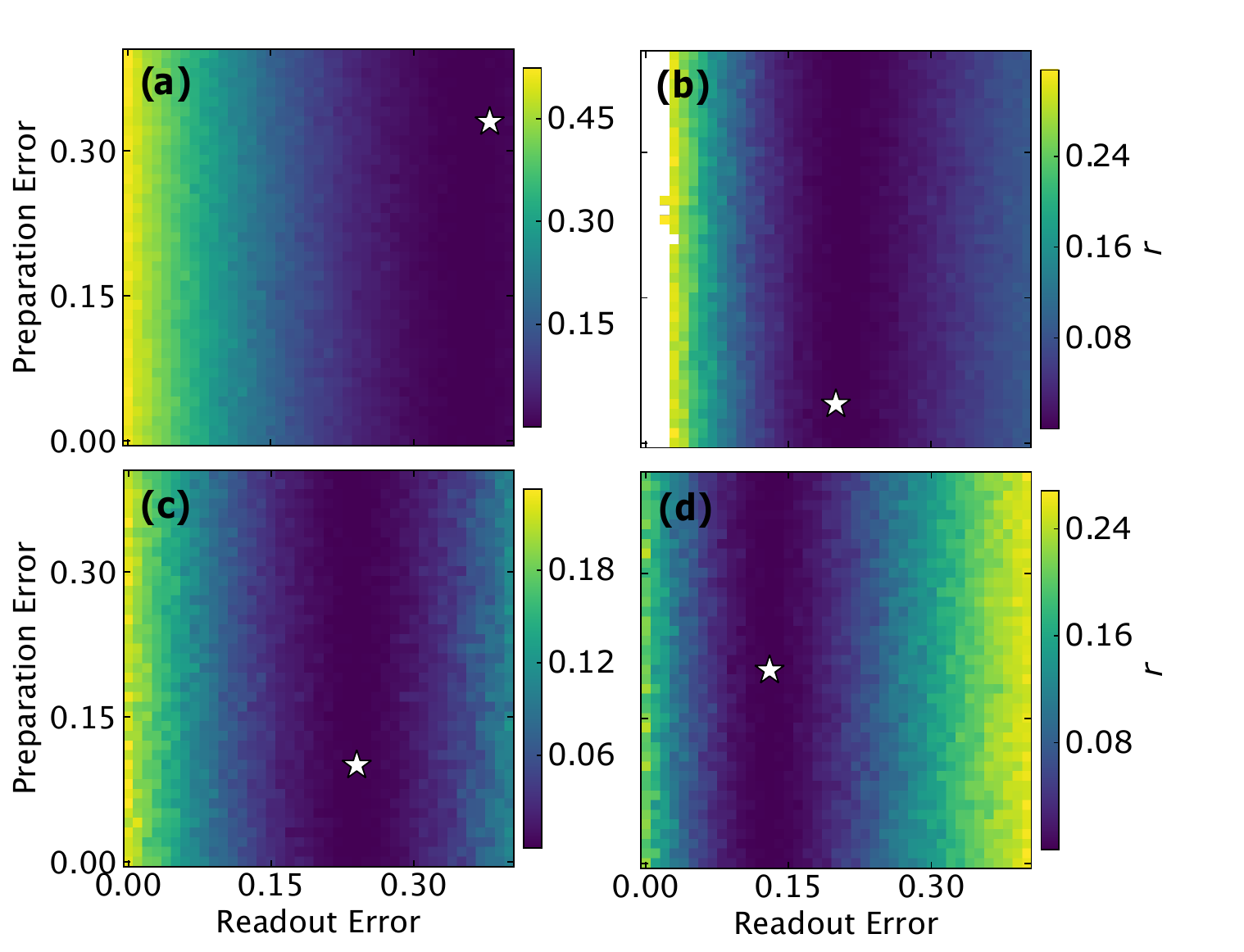}
  \caption{ Residual maps for the SPAM simulations in the short sequence-length regime.
    (a) Standard-pulse \(A_{\mathrm{SRB}}\).
    (b) Standard-pulse \(A_{\mathrm{XRB}}\).
    (c) Composite-pulse \(A_{\mathrm{SRB}}\).
    (d) Composite-pulse \(A_{\mathrm{XRB}}\).
    Each panel shows the squared residual between the simulated and experimental fitted parameter.
    White star marks the minimum-residual points.
     }
  \label{fig:V7_V13_case1_T2_SPAM}
\end{figure}

The SPAM residual maps in Fig.~\ref{fig:V7_V13_case1_T2_SPAM} show that \(A_{\mathrm{SRB}}\) and 
\(A_{\mathrm{XRB}}\) depend on the preparation and readout errors as expected. For a given readout error, 
the residuals are approximately independent of the preparation error, indicating that the fitted 
amplitudes are more sensitive to readout imperfections than to preparation imperfections in this sweep. 
The composite pulse also has lower residuals at lower readout error than the standard pulse, consistent 
with its larger experimental amplitudes.

\subsubsection{Miscalibration}

The miscalibration simulations included coherent control errors in the MW pulses, 
specifically over-rotation errors and \(R_z\) phase errors. These simulations test whether systematic 
control errors can reproduce the observed differences between the standard and composite implementations. 
For the over-rotation error, the ideal \(X_{\pi/2}\) rotation was replaced by \(X_{\pi/2(1+\epsilon)}\), 
where \(\epsilon\) is the over-rotation factor. The \(R_z\) phase error was modeled as an additional 
rotation about the \(z\) axis by an angle. A two-dimensional sweep of the over-rotation factor 
and \(R_z\) angle was performed. The over-rotation factor was swept from \(-0.25\) to 0.25 with 51 points, 
and the \(R_z\) angle was swept from \(-25\) to 25 radians with 51 points.

Coherent over-rotation and phase errors affect all seven fitted parameters, not only \(p\), \(u\), \(e_F\), 
and \(e_U\) as might be expected. This indicates that coherent miscalibration can also modify the 
effective amplitudes of the SRB and XRB responses. Overall, fewer than 10\% of the grid points across 
the standard- and composite-pulse miscalibration sweeps had at least one of the \(p\), \(A_{\mathrm{SRB}}\), 
\(e_F\), or \(e_U\) estimates excluded because its fitting uncertainty exceeded the removal threshold. 
These exclusions indicate that the SRB fit is poorly constrained in those regions. The 
residual maps for \(A_{\mathrm{SRB}}\) and \(A_{\mathrm{XRB}}\) are lower for the composite pulse than 
for the standard pulse, consistent with the larger experimental amplitudes observed for the composite 
implementation.

\subsubsection{Stochastic}

Stochastic simulations included independent \(X\), \(Y\), and \(Z\) Pauli-error channels as well as an 
isotropic depolarizing-error channel. The simulator appended a noise source with independent probabilities 
for each error type. For all four error types, the probabilities were swept from 0 to 0.3 with 101 points each.

\begin{figure}[htb]
  \centering
    \includegraphics[width=1\linewidth]
    {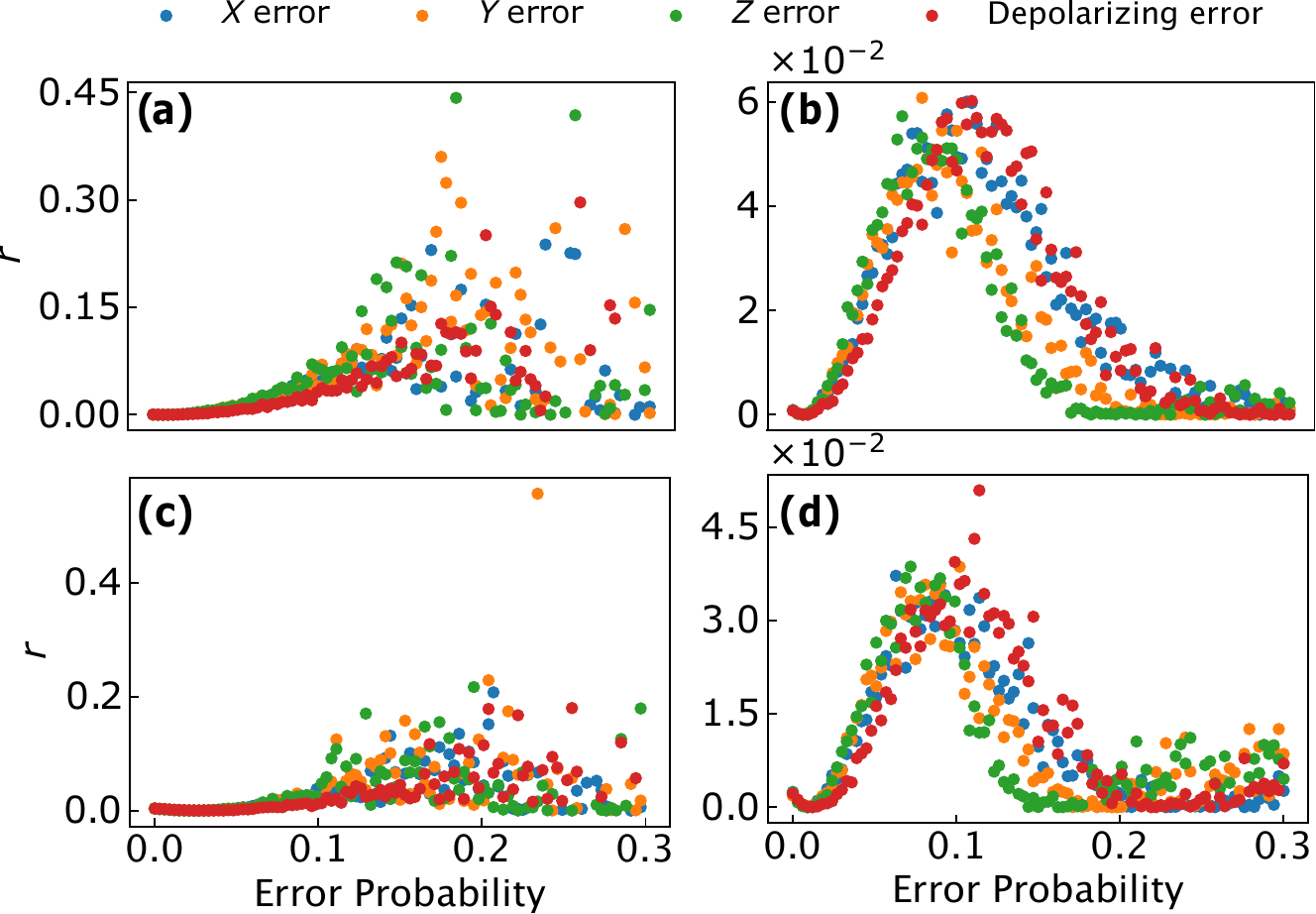}
  \caption{
    Residuals for the stochastic simulations in the short sequence-length regime.
    (a) Standard-pulse \(p\).
    (b) Standard-pulse \(u\).
    (c) Composite-pulse \(p\).
    (d) Composite-pulse \(u\).
    Each panel shows the squared residual between the simulated and experimental fitted parameter as a function of error probability for the independent \(X\), \(Y\), and \(Z\) Pauli-errors and the depolarizing-error channel.
    Lower residual indicates better agreement with experiment.
  }
  \label{fig:V7_V13_case1_T2_stochastic_1}
\end{figure}

\begin{figure}[htb]
  \centering
    \includegraphics[width=1\linewidth]
    {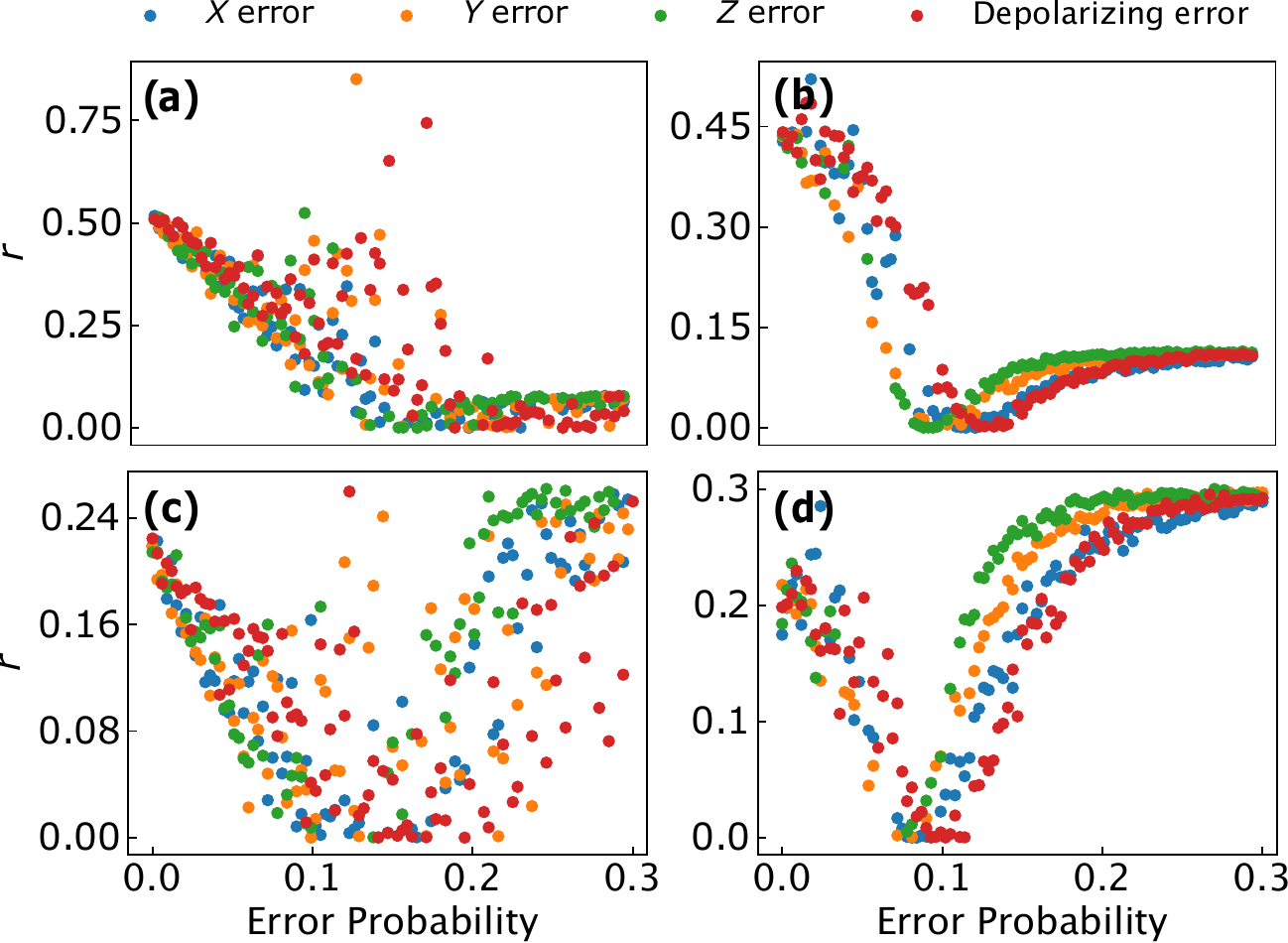}
  \caption{
    Residuals for the stochastic simulations in the short sequence-length regime.
    (a) Standard-pulse \(A_{\mathrm{SRB}}\).
    (b) Standard-pulse \(A_{\mathrm{XRB}}\).
    (c) Composite-pulse \(A_{\mathrm{SRB}}\).
    (d) Composite-pulse \(A_{\mathrm{XRB}}\).
    Each panel shows the squared residual between the simulated and experimental fitted parameter as a function of error probability for the independent \(X\), \(Y\), and \(Z\) Pauli-errors and the depolarizing-error channel.
    Lower residual indicates better agreement with experiment.
  }
  \label{fig:V7_V13_case1_T2_stochastic_2}
\end{figure}

\begin{figure*}[htb]
  \centering
    \includegraphics[width=0.7\linewidth]
    {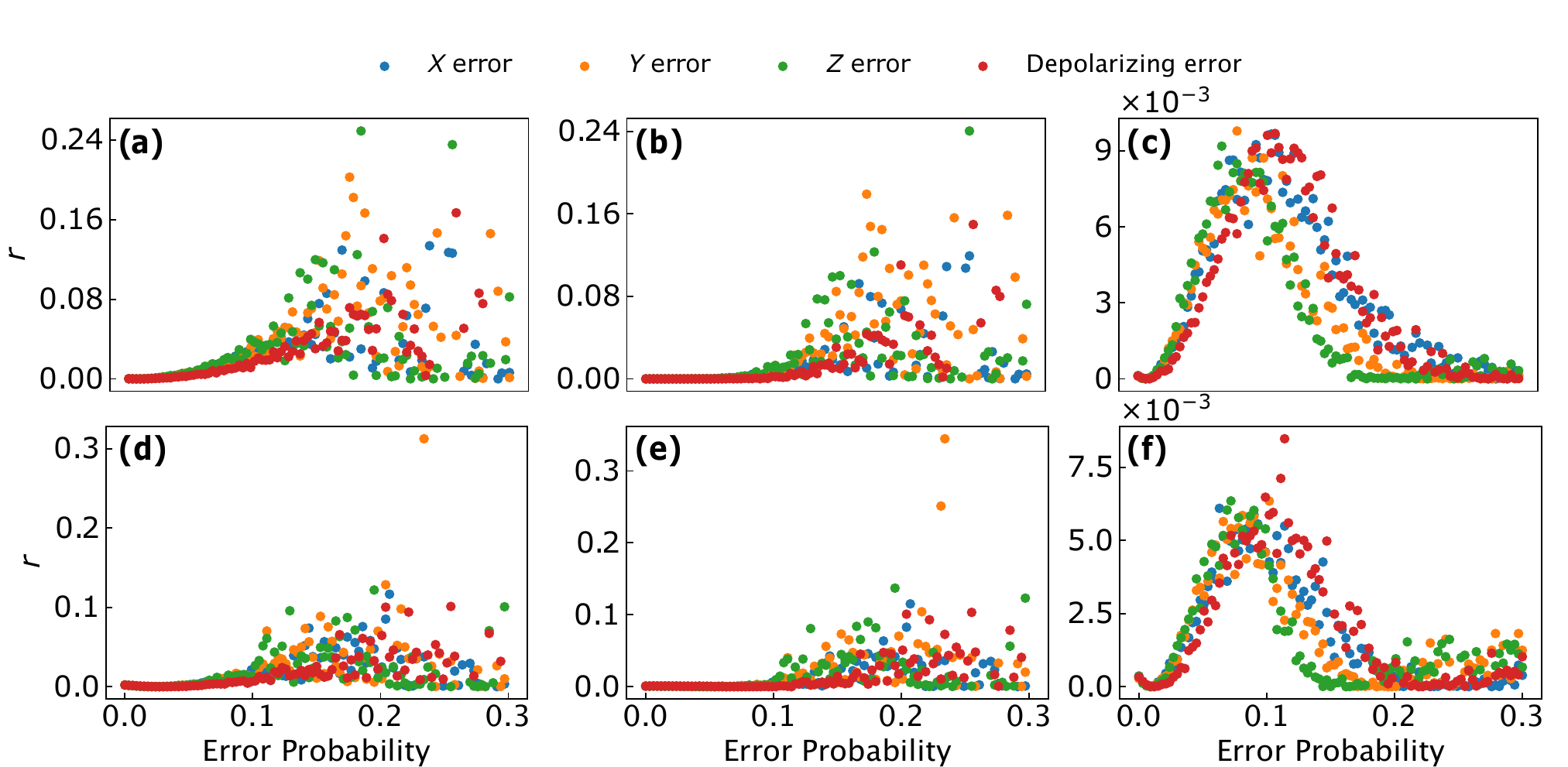}
  \caption{
    Residuals for the stochastic simulations in the short sequence-length regime.
    (a) Standard-pulse \(e_F\).
    (b) Standard-pulse \(e_U\).
    (c) Standard-pulse \(e_S\).
    (d) Composite-pulse \(e_F\).
    (e) Composite-pulse \(e_U\).
    (f) Composite-pulse \(e_S\).
    Each panel shows the squared residual between the simulated and experimental fitted parameter as a function of error probability for the independent \(X\), \(Y\), and \(Z\) Pauli-errors and the depolarizing-error channel.
    Lower residual indicates better agreement with experiment.
  }
  \label{fig:V7_V13_case1_T2_stochastic_3}
\end{figure*}

The stochastic simulations in Figs.~\ref{fig:V7_V13_case1_T2_stochastic_1}--\ref{fig:V7_V13_case1_T2_stochastic_3} 
show that all four error types produce similar residual trends. The \(u\), \(A_{\mathrm{XRB}}\), and 
\(e_S\) residuals show the clearest dependence on error probability, with both pulse implementations 
exhibiting a minimum residual at a nonzero error probability. This indicates that the experimental response 
is consistent with a stochastic-error component. The residuals for \(p\), \(A_{\mathrm{SRB}}\), \(e_U\), 
and \(e_F\) are less sensitive to the stochastic-error probability and no longer vary smoothly above 
error probabilities of approximately 0.1. This suggests that the simple time-independent 
stochastic model becomes less reliable at large error probabilities. 


\section{Discussion}\label{sec:discussion}

The SRB and XRB results reveal a trade-off between composite-pulse error cancellation and the additional 
duration of the composite implementation. Although composite pulses can compensate coherent errors arising 
from hyperfine structure and detuning, their longer duration increases exposure to decoherence and 
time-dependent imperfections \cite{Brown2004,Kabytayev2014}. In the short and intermediate regimes, the fitted 
results show lower effective error and higher unitarity for the standard pulse. We have not determined whether 
these differences are statistically significant. The two implementations have more similar fitted values for long 
sequences. The composite pulse instead produces systematically larger fitted 
amplitudes, consistent with a more favorable effective response to SPAM imperfections.
The sequence regimes are defined relative to \(T_2\), and the simulations use \(T_2\)-type dephasing.
Because randomized Clifford operations can partly average slowly varying detuning errors associated
with \(T_2^*\), these results characterize pulse performance under randomized benchmarking rather than
directly testing the \(T_2^*\)-limited behavior.

Within the simplified two-level model tested here, the residual comparisons indicate that SPAM
variations primarily affect fitted amplitudes, coherent miscalibration can affect all seven fitted
parameters, and stochastic noise can reduce unitarity and increase the stochastic-error estimate.
These comparisons identify modeled mechanisms that are consistent with aspects of the experimental
trends, but do not establish which mechanisms caused the observed behavior. No single error model
reproduces all fitted parameters across the full sweep range. This reflects the difficulty of
attributing individual benchmarking parameters to isolated microscopic mechanisms in a
fluorescence-averaged ensemble, where hyperfine structure, MW inhomogeneity, leakage, drift, and
non-Markovian noise can all contribute.

These results have direct implications for sensing-sequence design. When accumulated control error dominates, 
the results suggest the standard pulse may be preferable in the short and intermediate regimes, based on its 
lower fitted effective error and higher unitarity; we have not determined whether these differences are 
statistically significant. When maintaining 
fluorescence contrast is more important—for example, in sequences where weak signals must be distinguished 
from readout noise—the larger amplitudes of the composite pulse may be advantageous. The appropriate 
pulse choice therefore depends on whether the sequence is limited primarily by control error or by signal 
contrast.

There are, however, several limitations to consider. The benchmarking parameters are effective descriptors of a 
fluorescence-averaged ensemble rather than direct measurements of an isolated two-level qubit. Also, the
coherent/stochastic decomposition provided by XRB is not resolved in all regimes. 
Because the simulations use a simplified two-level model, they cannot fully capture these ensemble-specific 
effects. Future work could address these limitations using benchmarking protocols that account for correlated 
and non-Markovian errors, such as cycle benchmarking \cite{Erhard2019} or interleaved RB \cite{Magesan2012}, 
and by combining benchmarking with sensing-sequence optimization to select control protocols for both 
low gate error and maximal sensing performance.

\section{Conclusion}\label{sec:conclusion}

We compared standard and composite MW pulse implementations in an ensemble NV magnetometer using SRB 
and XRB with single-qubit Clifford gates constructed from a calibrated \(X_{\pi/2}\) primitive via a ZXZXZ 
decomposition. The two implementations were benchmarked for sequence-length regimes shorter than, comparable 
to, and longer than the coherence time \(T_2\).

The results show that composite pulses do not provide a universal advantage in the compiled ensemble-control 
system. In the short and intermediate regimes, the fitted results show slower SRB decay and higher unitarity for 
the standard pulses. We have not determined whether these differences are statistically significant. The two 
implementations have more similar fitted values for long sequences. The composite pulses, however, 
produce systematically larger fitted amplitudes, consistent with a better effective response to SPAM errors. 
This behavior reflects a trade-off between composite-pulse error cancellation and the additional duration of 
the composite implementation, which increases exposure to decoherence and time-dependent imperfections.

Simulations incorporating SPAM errors, coherent miscalibration, and stochastic noise illustrate how these 
mechanisms affect the SRB and XRB fitted parameters. These parameters help identify error mechanisms consistent with the 
measurements, but do not uniquely determine the microscopic noise model, as expected in an ensemble 
system.

These results demonstrate that pulse design alone does not determine operational performance in an ensemble 
NV sensor. Benchmarking protocols such as SRB and XRB can provide a practical framework for evaluating pulse 
sequences and can guide the selection of MW control protocols for sensing sequences in which both control 
error and signal contrast are important. More broadly, this work establishes a benchmarking framework for ensemble NV sensors that can be extended 
to optimize control protocols for specific sensing applications. By quantifying both the effective 
control error and the effective signal contrast, SRB and XRB enable a systematic, application-driven 
selection between standard and composite pulse implementations, moving beyond idealized single-qubit 
fidelity metrics toward protocols optimized for real-world sensing performance.

\appendix

\section{AllXY Calibration}\label{appendix:allxy_calibration}
\begin{figure*}[htb]
  \centering
    \includegraphics[width=1\linewidth]
    {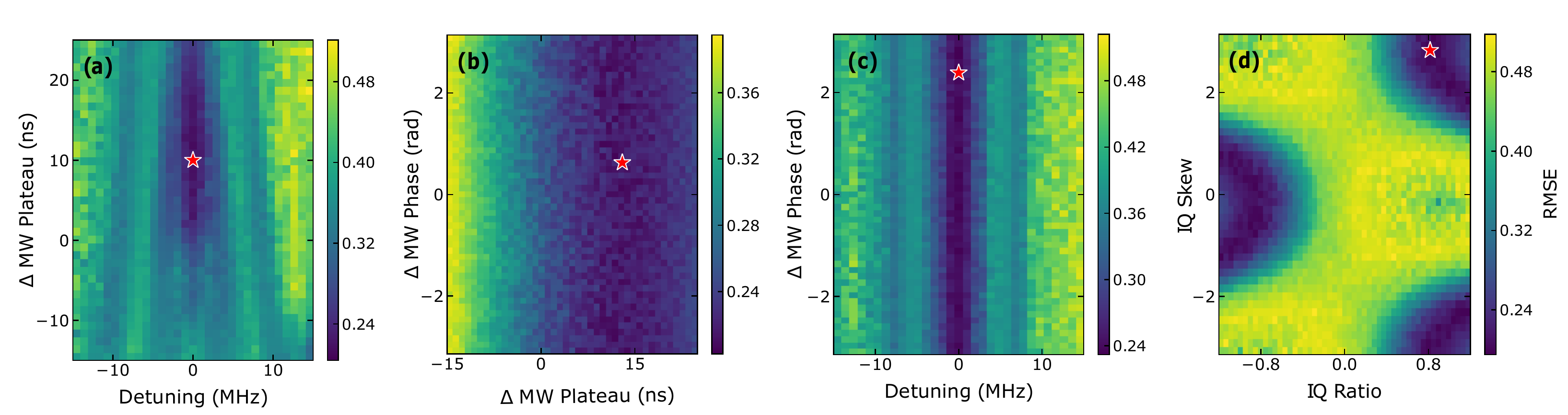}
  \caption{
    Two-dimensional RMSE maps for AllXY calibration of the standard MW pulse.
    The MW-plateau duration offset is defined relative to the $\pi/2$-pulse duration of $54~\mathrm{ns}$, determined from Rabi oscillations at the maximum available MW amplitude.
    Accordingly, a $\pi$ pulse was implemented using a MW plateau of twice this duration, corresponding to $108~\mathrm{ns}$
    (a) MW-plateau duration offset and detuning, with optimum values $\Delta t_{\mathrm{MW}}=10~\mathrm{ns}$ and $\Delta f=0~\mathrm{MHz}$.
    (b) MW-phase offset and detuning, with optimum values $\Delta\phi_{\mathrm{MW}}=2.39~\mathrm{rad}$ and $\Delta f=0~\mathrm{MHz}$.
    (c) MW-phase offset and MW-plateau duration offset, with optimum values $\Delta\phi_{\mathrm{MW}}=0.63~\mathrm{rad}$ and $\Delta t_{\mathrm{MW}}=13~\mathrm{ns}$.
    (d) IQ skew and ratio, with optimum values of $2.83$ and $0.82$, respectively.
    Red stars indicate the parameter combinations with minimum RMSE, with minimum values of 0.20, 0.23, 0.20, and 0.19 in panels (a)--(d), respectively.
  }
  \label{fig:allxy_rmse_experimental_maps}
\end{figure*}
AllXY calibration\cite{Reed2013} is a standard technique for characterizing MW-pulse errors. The sequence consists of 21 two-pulse combinations 
of identity, $X_{\pi/2}$, $Y_{\pi/2}$, $X_\pi$, and $Y_\pi$ operations. Each sequence has a known ideal outcome, allowing pulse errors to 
be identified from deviations between the measured and expected signals.

To characterize the effects of MW-plateau duration, detuning, relative phase, and IQ imbalance, AllXY calibration 
was performed using a standard MW pulse. Four two-dimensional calibration sweeps were performed. The first three sweeps varied 
combinations of the MW-plateau duration, detuning, and relative MW phase. These sweeps were used to identify MW 
parameters for which the AllXY response best matched the expected ideal values. The fourth sweep varied the IQ skew and 
ratio at the selected MW parameters.

For each parameter combination, the measured AllXY response was compared with its expected value using the root-mean-square error (Fig.~\ref{fig:allxy_rmse_experimental_maps}),

\begin{equation}
    \mathrm{RMSE}
    =
    \sqrt{
    \frac{1}{N}
    \sum_{i=1}^{N}
    \left(
    S_i^{\mathrm{meas}}
    -
    S_i^{\mathrm{exp}}
    \right)^2
    },
\end{equation}
where $S_i^{\mathrm{meas}}$ is the measured signal for sequence $i$, $S_i^{\mathrm{exp}}$ is its expected value, and $N=21$ is the number 
of AllXY sequences. The RMSE penalizes large deviations from the ideal response and therefore provides a conservative measure of the
overall calibration quality. This is appropriate because a single poorly performing sequence, such as $X_\pi X_\pi$ or $X_\pi Y_\pi$, 
can indicate a significant pulse-duration or phase error even if the remaining sequences perform reasonably well.

The RMSE landscapes for the four calibration sweeps are shown in
Fig.~\ref{fig:allxy_rmse_experimental_maps}; red stars mark the parameter
combinations with the minimum RMSE.

None of the tested parameter combinations produced a perfect match to the ideal AllXY response. This indicates that directly applying 
MW pulses without accounting for hyperfine structure and other ensemble-specific effects is insufficient to achieve ideal control 
in the present system.

Composite MW pulses can partially mitigate selected ensemble-specific control errors 
as demonstrated in Ref.~\cite{Chakravarty2026_2}. However, their additional pulse segments also increase the total sequence 
duration and can introduce additional sensitivity to decoherence, MW inhomogeneity, and calibration imperfections. Therefore, 
composite pulses do not universally improve the performance of the compiled Clifford gate set. Their benefit depends on the dominant 
error mechanisms and on the relationship between the composite-pulse duration and the relevant coherence times.


\section*{Acknowledgments}
The authors thank Lilian Childress and Romain Ruhlmann for valuable discussions, and Romain Ruhlmann, Vincent Halde, and David Roy-Guay from SBQuantum for support and for the use of the Quantum Demonstrator.

\section*{Competing Interests}
A. C.-D. has a financial interest in Keysight Technology Inc. and the use of True-Q
software. The other authors declare no conflicting interests.

\section*{Data availability statement}
The data that support the findings of this study are available from the corresponding author upon reasonable request.

\bibliographystyle{ieeetr}
\bibliography{ref}

\end{document}